\pdfoutput=1
\documentclass{article}

\usepackage{arxiv}

\usepackage[utf8]{inputenc} 
\usepackage[T1]{fontenc}    
\usepackage[hyphens]{url}   
\usepackage{booktabs}       
\usepackage{amsfonts}       
\usepackage{amsmath}
\usepackage{nicefrac}       
\usepackage{microtype}      
\usepackage{graphicx}
\usepackage[table]{xcolor}
\usepackage{array}
\usepackage{textcomp}
\usepackage[section]{placeins} 
\usepackage[font=small,labelfont=bf,labelsep=period]{caption}
\usepackage[numbers,square,sort&compress]{natbib}
\usepackage{hyperref}       
\usepackage{doi}

\hypersetup{colorlinks=true, linkcolor=blue!50!black, citecolor=blue!50!black, urlcolor=blue!50!black}


\newcommand{\tabnote}[1]{\par\smallskip\begin{minipage}{\linewidth}\footnotesize\raggedright #1\end{minipage}}

\title{AI-generated text in published peer review reports in rheumatology}

\newcommand{\orcid}[1]{\href{https://orcid.org/#1}{\includegraphics[scale=0.06]{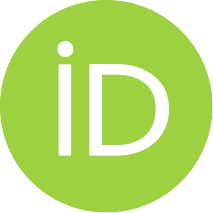}}\hspace{1mm}}

\author{%
  \orcid{0000-0002-1591-0467}Alfredo Madrid-García\textsuperscript{a,*} \And
  \orcid{0000-0002-0966-2778}Dalifer Freites-Núñez\textsuperscript{b} \And
  \orcid{0000-0001-5070-4178}Beatriz Merino-Barbancho\textsuperscript{a}
}

\date{%
  \small
  \textsuperscript{a}Independent researcher, Madrid, Spain\\
  \textsuperscript{b}Grupo de Patología Musculoesquelética. Hospital Clínico San Carlos. Instituto de Investigación Sanitaria San Carlos (IdISSC), Madrid, Spain\\[4pt]
  \textsuperscript{*}Corresponding author: Alfredo Madrid-García, Madrid, Spain. E-mail: \href{mailto:fredymad@msn.com}{\texttt{fredymad@msn.com}}%
}

\renewcommand{\headeright}{A Preprint}
\renewcommand{\undertitle}{A Preprint}
\renewcommand{\shorttitle}{AI-generated text in rheumatology peer review reports}

\hypersetup{
  pdftitle={AI-generated text in published peer review reports in rheumatology},
  pdfauthor={Alfredo Madrid-García, Dalifer Freites-Núñez, Beatriz Merino-Barbancho},
  pdfkeywords={Artificial intelligence, Large language models, Peer review, Scholarly publishing, Research integrity, Rheumatology},
}

\begin{document}
\maketitle

\begin{abstract}
\textbf{Objectives:} To estimate the proportion of published rheumatology peer review reports classified as containing AI-generated text, and to compare reports from 2024--2026 with those written before the release of ChatGPT.

\textbf{Methods:} We analysed public reviewer reports from \emph{BMC Rheumatology} (2017--2026) and from \emph{PLOS ONE} rheumatology articles (2021--2026). English-language reports of at least 50 words were classified with Pangram 4.1 and considered positive if at least one segment was labelled AI-generated. Reports from the release of ChatGPT to the end of 2023 formed a transition period. A stratified subsample of 100 was also classified with GPTZero (2026-11-04-base).

\textbf{Results:} We included 2,470 reports on 970 articles. None of the 1,029 reports written before the release of ChatGPT was positive, compared with 406 of 1,171 (34.7\%; 95\% CI 31.0--38.3) in 2024--2026. The proportion rose in both journals, and overall from 3.1\% in 2023 to 60.5\% in 2026 (to 19 November). In 202 of the 406 positive reports (49.8\%), the whole text was classified as AI-generated. In exploratory comparisons, later-round reports were more often positive than first-round reports, but not when the same reviewer's reports were compared; anonymous and identified reviewers did not clearly differ. In 75 post-ChatGPT reports, weighted agreement between detectors was 86.9\% (kappa 0.71; 95\% CI 0.51--0.91).

\textbf{Conclusions:} No pre-ChatGPT report was classified as containing AI-generated text, compared with about a third in 2024--2026, rising from 12.3\% in 2024 to 60.5\% in 2026. Given this increase, rheumatology journals should consider publishing peer review reports and ask reviewers to disclose AI use.
\end{abstract}


\paragraph{Statement of clinical significance}\mbox{}

\smallskip\noindent\textbf{What was already known}\par
\noindent In 15 rheumatology journals, we previously found that 39.5\% of abstracts from 2026 were classified as containing AI-generated text, compared with none from 2021--2022. Most rheumatology journals prohibit reviewers from uploading manuscripts to AI tools, but little is known about AI-generated text in their peer review reports, which are generally confidential.\par

\smallskip\noindent\textbf{What this study adds}\par
\noindent In \emph{BMC Rheumatology} and \emph{PLOS ONE}, none of the 1,029 rheumatology peer review reports written before the release of ChatGPT was classified as containing AI-generated text, compared with 34.7\% of those from 2024--2026 and 60.5\% of those from 2026 (to 19 November). In about half of the positive reports from 2024--2026, the whole text was classified as AI-generated.\par

\smallskip\noindent\textbf{How this study might affect research, practice or policy}\par
\noindent Rheumatology journals should consider publishing peer review reports, so that these changes can be studied independently, and ask reviewers to disclose any use of AI. Further research should examine how reviewers use these tools and whether this affects the quality of their reports.\par

\section{Introduction}\label{sec:1}

Peer review is the main check a manuscript receives before it becomes part of the evidence. Reviewers are asked for their own expert judgement and receive manuscripts in confidence. In recent years, this system has come under strain. The rate of submission growth has exceeded available peer review capacity~\citep{Islamaj2026}. In 2022, Scopus and Web of Science indexed about 47\% more articles than in 2016, whereas the number of practising scientists grew little~\citep{Hanson2024}. The burden is also unevenly distributed. In biomedicine, an estimated 20\% of researchers performed between 69\% and 94\% of all peer reviews in 2015~\citep{Kovanis2016}. Moreover, peer review is specialised work that is generally voluntary, unpaid and largely unrewarded~\citep{Aczel2021,Bergstrom2026}.

Under these circumstances, large language models (LLMs) offer reviewers a means of reducing their workload. Reviewers can now obtain detailed comments on a given manuscript almost instantly~\citep{Sun2026}, which brings new risks. A report drafted by an LLM may not reflect what the reviewer actually thinks, and uploading a manuscript to an external tool may breach its confidentiality. LLMs may also introduce bias and make reviews more uniform~\citep{Nabavi2026}.

Several studies have examined the extent of AI-generated text in peer review. Pangram is a commercial detector of AI-generated text~\citep{Glickenhaus2026}. An earlier version classified about 21\% of the 75,800 reviews submitted to ICLR 2026, a major machine learning conference, as fully AI-generated, and found signs of AI use in more than half~\citep{Naddaf2025}. In an analysis of 10,389 peer review reports submitted to \emph{Organization Science} between 2021 and 2026, Gartenberg et al. found that the proportion of reviews showing evidence of AI use exceeded 30\% by the end of the study period~\citep{Gartenberg2026}. In \emph{Nature Communications}, the estimated share of reviewer text per article generated or substantially modified by AI reached 14.2\% for articles published in 2025, compared with about 5\% for those published in 2017--2022~\citep{Dong2026}.

Evidence of AI-generated text in medical peer review remains limited. In an international survey of reviewers for medical journals, 70.3\% said they had never used AI chatbots for peer review~\citep{Ng2026}. The American Association for Cancer Research analysed 29,544 reviewer comments submitted to its 10 journals from 2021 to 2024. AI-generated text was detected in 4.8\% of the comments from 2024, compared with 0.03\% of those from 2021 to the third quarter of 2022, which the authors considered false positives~\citep{Evanko2025}.

As of October 2025, 45 of 58 rheumatology journals with an impact factor (77.6\%) had guidance on AI use by reviewers, which in most cases prohibited uploading manuscripts to AI tools~\citep{Fedorchenko2026}. In our previous study of 15 rheumatology journals, Pangram classified none of 600 abstracts from 2021--2022 as containing AI-generated text, compared with 39.5\% of those from 2026~\citep{MadridGarcia2026}. Little is known about the extent of AI-generated text in peer review reports in rheumatology, partly because these reports are generally confidential.

An exception is \emph{BMC Rheumatology}, which has made peer review reports publicly available since its launch in 2017~\citep{Mockridge2017}. \emph{PLOS ONE}, which also publishes research on rheumatic and musculoskeletal diseases, makes peer review histories available when authors opt to publish them. Using these two sources, we aimed to estimate the proportion of peer review reports classified as containing AI-generated text and to compare reports from 2024--2026 with those written before the public release of ChatGPT.

\section{Methods}\label{sec:2}

\subsection{Study design}\label{sec:2.1}

The unit of analysis was the report written by one reviewer in one round of review. Reports written before the public release of ChatGPT on 30 November 2022 served as a negative control for the detector. We treated the period from that date to 31 December 2023 as a transition and 2024--2026 as the period of interest. Wherever possible, we followed the methods of our study of AI-generated text in titles and abstracts in rheumatology journals, so that both studies are comparable~\citep{MadridGarcia2026}.

\subsection{Journal selection}\label{sec:2.2}

We selected two open access journals that publish peer review reports under a Creative Commons Attribution 4.0 (CC BY 4.0) licence, so that reports on rheumatology articles could be compared between a specialty journal and a general one. \emph{BMC Rheumatology} has published its reviewer reports since its launch in 2017, as individual PDF files in the peer review history of each article. In \emph{PLOS ONE}, a multidisciplinary journal, authors choose whether to publish the peer review history. When they do, the decision letters, which include each reviewer's comments, are available in the article's full-text XML in PubMed Central (PMC).

\subsection{Reports}\label{sec:2.3}

\subsubsection*{\emph{BMC Rheumatology}}

On 19 December 2026, we identified all publications of any type in the journal's Springer Link catalogue (n = 706) and downloaded every reviewer report linked to them. Authors' responses, manuscripts and editorial correspondence were not downloaded. A second search on 21 December 2026 found no new publications or reports. At least one report was available for 651 of the 706 publications (92.2\%), giving a total of 2,548 reports. We assigned each report the date shown in the peer review history, which matched the date in the PDF header in all but one report. Review rounds were numbered consecutively from the manuscript version in the file name of each report, with round 1 defined as the first version of the article with at least one public report.

\subsubsection*{\emph{PLOS ONE}}

Articles on rheumatic and musculoskeletal diseases published in \emph{PLOS ONE} from 2021 to 2026 were identified on 21 December 2026 from three independent sources: (A) the subject ``Rheumatology'' of the PLOS taxonomy, through the PLOS Search API; (B) one of 17 MeSH headings for rheumatic diseases as a major topic, in PubMed; and (C) one of 23 search terms in the title or abstract, in Europe PMC (Supplementary Methods~\ref{sec:S1}). The three sources identified 1,515 articles. We included the 870 articles identified by at least two sources and did not screen them further by topic; 628 were identified by all three sources.

We downloaded the PMC XML of all 870 candidates. From each decision letter, we extracted the free-text comments of each reviewer to the authors, the reviewer's answer to the question of whether their identity could be made public, and the date of the letter. Of the 870 articles, 328 included decision letters and 325 had at least one reviewer's report, giving 1,117 reports. Reports in \emph{PLOS ONE} are not dated individually, so each report was dated with the date of its decision letter. Thirty-five eligible reports had no date. The editorial history of their articles placed them within the 2024--2026 period, so they were assigned to it but excluded from the main analyses by year (Supplementary Methods~\ref{sec:S2}). Rounds were numbered consecutively, with round 1 defined as the first decision letter with at least one report.

\subsection{Text preparation and eligibility}\label{sec:2.4}

For \emph{BMC Rheumatology}, we extracted the text of each PDF and used an automated cleaning step to remove the report header, the publisher's standard prompts, the questions from the structured review form and the reviewer's closing signature. For \emph{PLOS ONE}, the same step removed headers and signatures from the extracted comments. Cases that this step did not cover, such as opening lines that repeated the title of the manuscript, were resolved individually and are listed with the code. A few reports also contained comments addressed to the editor, which had been published with the report and were kept.

Reports were classified as identified if the reviewer's identity had been made public, either in the journal's statement or through a signature in the report, and as anonymous if it had not. Eight eligible \emph{PLOS ONE} reports had no information on identity and were excluded from the comparison by identity.

Reports were eligible if they contained the reviewer's own comments without the authors' responses, were written in English and had at least 50 words after cleaning, the minimum length accepted by Pangram. The seven eligible reports on retracted articles were not excluded.

After the texts had been processed, a random sample of 300 eligible reports (201 from \emph{BMC Rheumatology} and 99 from \emph{PLOS ONE}) was reviewed manually against the source documents.

\subsection{Classification with Pangram}\label{sec:2.5}

Pangram labels each segment of a text as human-written, AI-assisted or AI-generated and returns an overall label for the whole text. We submitted the 2,470 eligible reports through the provider's batch API (model pangram-4, version 4.1). Of these, 28 from \emph{PLOS ONE} were identified after the first submission and were sent later, in separate batches. Only the cleaned text and an identifier made up of the article, version and reviewer numbers were sent, without the name of the journal or the reviewer. Each batch contained reports from a single journal and year (undated reports formed separate batches), and batches were sent in random order. The Pangram analyses cost US\$354.84 (US\$0.04 per 100 words or part thereof in each report), including a pilot of 20 reports that were then resubmitted with the rest. The two submissions, made on the same day, gave the same overall label and the same segments for all 20 reports. This indicates that the classification was repeatable, not that it was accurate.

\subsection{Outcomes}\label{sec:2.6}

The primary outcome was the presence of AI-generated text, defined as at least one segment of the report classified as AI-generated (hereafter, a positive report). The secondary outcome also counted segments classified as AI-assisted. Because Pangram analyses each item of a list as a separate, often very short, segment, we also used two alternative definitions as sensitivity analyses: at least 50\% of the words of the report in segments classified as AI-generated, using the word counts returned by Pangram, and an overall label of ``AI Generated'' or ``AI Detected''. Two further thresholds were examined in exploratory analyses (Supplementary Methods~\ref{sec:S3} and Supplementary Table~\ref{tab:S1}). To describe the amount of text classified as AI-generated, we also calculated the proportion of fully AI-generated reports, that is, those with all their words in AI-generated segments, the median proportion of words in these segments among positive reports, and the mean proportion among all reports, counting those that had none (Supplementary Table~\ref{tab:S2}).

\subsection{Agreement with GPTZero}\label{sec:2.7}

To assess agreement between detectors, we also classified a subsample of 100 reports with GPTZero~\citep{Adam2026}. The subsample was stratified by period and Pangram result in a 1:1:2 ratio: 25 reports written before the release of ChatGPT, all of them negative with Pangram; 25 later reports negative with Pangram; and 50 later reports positive with Pangram. It was drawn from 2,435 of the 2,470 reports, without the seven on retracted articles and the 28 added after the first submission to Pangram. Positive reports were oversampled so that the subsample contained equal numbers of positive and negative reports. Within each stratum, reports were selected in a pseudorandom order generated from a fixed seed.

Each report of the subsample was sent individually, in random order, to GPTZero (2026-11-04-base). A report was considered positive with GPTZero if it was labelled as AI-generated or mixed. We estimated the proportion of reports positive with GPTZero in each stratum, with Wilson 95\% confidence intervals (CIs). For the period after the release of ChatGPT, we also estimated overall agreement, Cohen's kappa and the proportion of reports positive with GPTZero. Because positive reports had been oversampled, these estimates were weighted by the inverse of the sampling fraction (Supplementary Methods~\ref{sec:S3}), with 95\% CIs from a stratified bootstrap (10,000 replicates). In exploratory analyses, we repeated these estimates for 2024--2026 only and with other definitions of a positive report (Supplementary Table~\ref{tab:S1}).

\subsection{Statistical analysis}\label{sec:2.8}

We calculated the proportion of positive reports by period, year and journal. The primary comparison was the difference in this proportion between 2024--2026 and the period before the release of ChatGPT. For 2024--2026, we also compared the two journals, identified and anonymous reviewers, and first and later rounds of review. Because the proportion of positive reports changed over time, we repeated these comparisons among reports from the same year and, in the comparisons by identity and round, from the same journal. We also examined how the undated \emph{PLOS ONE} reports, which the within-year comparisons exclude, affected the comparison between journals, and compared the first-round report with the first later eligible report by the same reviewer on the same article. These analyses, and others by report length, month and article, were exploratory (Supplementary Methods~\ref{sec:S3} and Supplementary Table~\ref{tab:S1}).

Because reports on the same article are not independent, 95\% CIs were obtained from a bootstrap that resampled articles with all their reports, within each journal and period or year (10,000 replicates). When no report was positive, we give the upper limit of the Wilson 95\% CI, which assumes that reports are independent. Because no report from before the release of ChatGPT was positive, differences between periods are given without a CI (Supplementary Methods~\ref{sec:S3}).

In sensitivity analyses, we repeated the primary comparison with the secondary outcome and the two alternative definitions (section~\ref{sec:2.6}), in reports of at least 150 words, and in first-round reports only. No adjustment was made for multiple comparisons. Analyses were performed in Python 3.13.

\section{Results}\label{sec:3}

\subsection{Peer review reports}\label{sec:3.1}

The 976 articles with public reports (651 in \emph{BMC Rheumatology} and 325 in \emph{PLOS ONE}) provided 3,665 reports. We excluded 1,195, in this order: 118 had no text after cleaning, 1,071 had fewer than 50 words, three were not in English, two were mixed with the authors' responses and one contained only the answers to the review form. The analysis included 2,470 reports on 970 articles (1,648 reports from \emph{BMC Rheumatology} and 822 from \emph{PLOS ONE}) (Table~\ref{tab:1}). Of these, 1,029 were written before the release of ChatGPT, 270 in the transition period and 1,171 in 2024--2026. The dated reports were written between 25 September 2017 and 19 November 2026.

\begin{table}[tbp]
\caption{Characteristics of the eligible peer review reports, by journal.}\label{tab:1}
\centering\small
\setlength{\tabcolsep}{4pt}
\begin{tabular}{@{}>{\raggedright\hangindent=1em\arraybackslash}p{\dimexpr(\linewidth-6\tabcolsep)*3372/9072\relax}>{\raggedleft\arraybackslash}p{\dimexpr(\linewidth-6\tabcolsep)*1900/9072\relax}>{\raggedleft\arraybackslash}p{\dimexpr(\linewidth-6\tabcolsep)*1900/9072\relax}>{\raggedleft\arraybackslash}p{\dimexpr(\linewidth-6\tabcolsep)*1900/9072\relax}@{}}
\toprule
\textbf{Characteristic} & \textbf{\emph{BMC Rheumatology}} & \textbf{\emph{PLOS ONE}} & \textbf{Total} \\
\midrule
Articles & 648 & 322 & 970 \\
Reports & 1,648 & 822 & 2,470 \\
\addlinespace[3pt]
\multicolumn{4}{@{}l}{\textbf{Period}}\\
\leftskip=1em Before the release of ChatGPT & 744 (45.1) & 285 (34.7) & 1,029 (41.7) \\
\leftskip=1em Transition & 107 (6.5) & 163 (19.8) & 270 (10.9) \\
\leftskip=1em 2024--2026 & 797 (48.4) & 374 (45.5) & 1,171 (47.4) \\
\addlinespace[3pt]
\multicolumn{4}{@{}l}{\textbf{Round of review}}\\
\leftskip=1em First & 1,323 (80.3) & 632 (76.9) & 1,955 (79.1) \\
\leftskip=1em Later & 325 (19.7) & 190 (23.1) & 515 (20.9) \\
\addlinespace[3pt]
\multicolumn{4}{@{}l}{\textbf{Reviewer}}\\
\leftskip=1em Identified & 653 (39.6) & 208 (25.3) & 861 (34.9) \\
\leftskip=1em Anonymous & 995 (60.4) & 606 (73.7) & 1,601 (64.8) \\
\leftskip=1em No information & 0 & 8 (1.0) & 8 (0.3) \\
\addlinespace[3pt]
\multicolumn{4}{@{}l}{\textbf{Length}}\\
\leftskip=1em Words, median (interquartile range) & 228 (133--384) & 243 (135--420) & 231 (134--402) \\
\leftskip=1em At least 150 words & 1,158 (70.3) & 580 (70.6) & 1,738 (70.4) \\
\bottomrule
\end{tabular}
\tabnote{Values are number (\%) of reports unless otherwise stated. Transition: 30 November 2022 to 31 December 2023. The 35 undated \emph{PLOS ONE} reports are included in 2024--2026.}
\end{table}

\subsection{AI-generated text over time}\label{sec:3.2}

\begin{figure}[tbp]
\centering
\includegraphics[width=\linewidth,height=0.82\textheight,keepaspectratio]{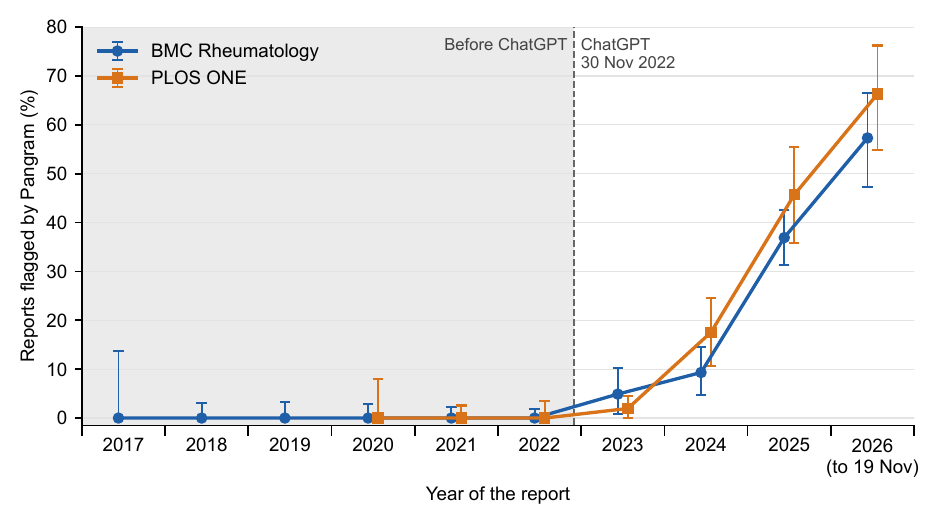}
\caption{Proportion of peer review reports classified as containing AI-generated text, by journal and year of the report. Bars are 95\% confidence intervals, from the bootstrap or, when no report was positive, by Wilson's method. The points for 2022 include 15 reports written after the release of ChatGPT, and those for 2026 cover reports up to 19 November. The dashed line marks the public release of ChatGPT, and the shaded area the period before it. The 35 undated \emph{PLOS ONE} reports are not shown.}\label{fig:1}
\end{figure}

None of the 1,029 reports written before the release of ChatGPT was classified as containing AI-generated text (upper limit of the 95\% CI 0.4\%), compared with 406 of 1,171 reports (34.7\%; 95\% CI 31.0--38.3) in 2024--2026 (Table~\ref{tab:2}), a difference of 34.7 percentage points. The proportion increased every year, from 3.1\% in 2023 to 12.3\% in 2024, 38.9\% in 2025 and 60.5\% in 2026 (to 19 November), and the increase was seen in both journals (Figure~\ref{fig:1}).

\begin{table}[tbp]
\caption{Peer review reports classified as containing AI-generated text, by period, year and journal.}\label{tab:2}
\centering\small
\setlength{\tabcolsep}{4pt}
\begin{tabular}{@{}>{\raggedright\hangindent=1em\arraybackslash}p{\dimexpr(\linewidth-6\tabcolsep)*2112/9072\relax}>{\raggedleft\arraybackslash}p{\dimexpr(\linewidth-6\tabcolsep)*2320/9072\relax}>{\raggedleft\arraybackslash}p{\dimexpr(\linewidth-6\tabcolsep)*2320/9072\relax}>{\raggedleft\arraybackslash}p{\dimexpr(\linewidth-6\tabcolsep)*2320/9072\relax}@{}}
\toprule
\textbf{Period or year} & \textbf{\emph{BMC Rheumatology}} & \textbf{\emph{PLOS ONE}} & \textbf{Total} \\
\midrule
\multicolumn{4}{@{}l}{\textbf{Period}}\\
\leftskip=1em Before the release of ChatGPT & 0/744 (0; 0--0.5) & 0/285 (0; 0--1.3) & 0/1,029 (0; 0--0.4) \\
\leftskip=1em Transition & 5/107 (4.7; 0.9--9.9) & 3/163 (1.8; 0--4.2) & 8/270 (3.0; 1.1--5.4) \\
\leftskip=1em 2024--2026 & 264/797 (33.1; 28.8--37.5) & 142/374 (38.0; 31.6--44.3) & 406/1,171 (34.7; 31.0--38.3) \\
\addlinespace[3pt]
\multicolumn{4}{@{}l}{\textbf{Year of the report}}\\
\leftskip=1em 2017 & 0/24 (0; 0--13.8) & -- & 0/24 (0; 0--13.8) \\
\leftskip=1em 2018 & 0/123 (0; 0--3.0) & -- & 0/123 (0; 0--3.0) \\
\leftskip=1em 2019 & 0/112 (0; 0--3.3) & -- & 0/112 (0; 0--3.3) \\
\leftskip=1em 2020 & 0/129 (0; 0--2.9) & 0/44 (0; 0--8.0) & 0/173 (0; 0--2.2) \\
\leftskip=1em 2021 & 0/161 (0; 0--2.3) & 0/146 (0; 0--2.6) & 0/307 (0; 0--1.2) \\
\leftskip=1em 2022 & 0/200 (0; 0--1.9) & 0/105 (0; 0--3.5) & 0/305 (0; 0--1.2) \\
\leftskip=1em 2023 & 5/102 (4.9; 0.9--10.3) & 3/153 (2.0; 0--4.5) & 8/255 (3.1; 1.1--5.7) \\
\leftskip=1em 2024 & 22/236 (9.3; 4.8--14.5) & 23/131 (17.6; 10.7--24.6) & 45/367 (12.3; 8.3--16.4) \\
\leftskip=1em 2025 & 144/390 (36.9; 31.4--42.5) & 53/116 (45.7; 35.8--55.4) & 197/506 (38.9; 34.1--43.8) \\
\leftskip=1em 2026 & 98/171 (57.3; 47.3--66.5) & 61/92 (66.3; 54.8--76.2) & 159/263 (60.5; 53.0--67.5) \\
\bottomrule
\end{tabular}
\tabnote{Values are positive reports/total (\%; 95\% CI). The CIs are from the bootstrap or, when no report was positive, by Wilson's method. Transition: 30 November 2022 to 31 December 2023; 15 of the 305 reports from 2022 belong to this period. Reports from 2026 are up to 19 November. The 35 undated \emph{PLOS ONE} reports are included in 2024--2026 but not in any year. CI, confidence interval.}
\end{table}

In the 406 positive reports from 2024--2026, a median of 98\% of the words (interquartile range 60--100\%) were in segments classified as AI-generated. In 202 of these reports (49.8\%), the whole text was classified as AI-generated. These fully AI-generated reports made up 17.3\% (95\% CI 14.3--20.3) of all reports from 2024--2026: 3.0\% in 2024, 19.2\% in 2025 and 34.6\% in 2026 (Supplementary Table~\ref{tab:S2}). Across all reports, the mean proportion of words in AI-generated segments was 27.0\% (95\% CI 23.8--30.4) in 2024--2026 and 50.5\% (42.9--57.7) in 2026 (Supplementary Table~\ref{tab:S2}).

\subsection{Sensitivity analyses}\label{sec:3.3}

No report from before the release of ChatGPT was positive in any sensitivity analysis (Table~\ref{tab:3}). In 2024--2026, the proportion of positive reports ranged from 27.6\% to 36.2\% with the other definitions of a positive report (Table~\ref{tab:3} and Supplementary Table~\ref{tab:S1}). It was 40.3\% in reports of at least 150 words and 31.5\% in first-round reports.

\begin{table}[tbp]
\caption{Primary comparison, sensitivity analyses and exploratory comparisons.}\label{tab:3}
\centering\small
\setlength{\tabcolsep}{4pt}
\begin{tabular}{@{}>{\raggedright\hangindent=1em\arraybackslash}p{\dimexpr(\linewidth-6\tabcolsep)*2832/9072\relax}>{\raggedleft\arraybackslash}p{\dimexpr(\linewidth-6\tabcolsep)*2320/9072\relax}>{\raggedleft\arraybackslash}p{\dimexpr(\linewidth-6\tabcolsep)*2220/9072\relax}>{\raggedleft\arraybackslash}p{\dimexpr(\linewidth-6\tabcolsep)*1700/9072\relax}@{}}
\toprule
\textbf{Analysis} & \textbf{2024--2026} & \textbf{Before the release of ChatGPT} &  \\
\midrule
\multicolumn{4}{@{}l}{\textbf{Primary comparison and sensitivity analyses}}\\
\leftskip=1em Primary comparison & 406/1,171 (34.7; 31.0--38.3) & 0/1,029 (0; 0--0.4) &  \\
\leftskip=1em AI-generated or AI-assisted segment & 424/1,171 (36.2; 32.6--39.8) & 0/1,029 (0; 0--0.4) &  \\
\leftskip=1em At least 50\% of the words AI-generated & 323/1,171 (27.6; 24.0--31.1) & 0/1,029 (0; 0--0.4) &  \\
\leftskip=1em Overall label & 400/1,171 (34.2; 30.6--37.8) & 0/1,029 (0; 0--0.4) &  \\
\leftskip=1em Reports of at least 150 words & 327/811 (40.3; 36.1--44.5) & 0/746 (0; 0--0.5) &  \\
\leftskip=1em First-round reports only & 280/889 (31.5; 28.0--35.0) & 0/857 (0; 0--0.4) &  \\
\midrule
\multicolumn{4}{@{}l}{\textbf{Exploratory comparisons, 2024--2026}}\\
\textbf{Comparison} & \textbf{A} & \textbf{B} & \textbf{Difference A $-$ B, points (95\% CI)} \\
\midrule
\leftskip=1em \emph{PLOS ONE} (A) vs \emph{BMC Rheumatology} (B) & 142/374 (38.0; 31.6--44.3) & 264/797 (33.1; 28.8--37.5) & 4.8 ($-$2.9 to 12.5) \\
\leftskip=1em Anonymous (A) vs identified (B) reviewers & 282/831 (33.9; 29.7--38.3) & 123/337 (36.5; 30.7--42.4) & $-$2.6 ($-$9.3 to 4.4) \\
\leftskip=1em First (A) vs later (B) rounds & 280/889 (31.5; 28.0--35.0) & 126/282 (44.7; 37.7--51.5) & $-$13.2 ($-$19.7 to $-$6.6) \\
\bottomrule
\end{tabular}
\tabnote{Values are positive reports/total (\%; 95\% CI). The CIs are from the bootstrap or, when no report was positive, by Wilson's method. Differences were calculated from unrounded proportions. Exploratory comparisons in this table are not adjusted for the year of the report or other factors. Three reports without information on the reviewer's identity are not included in that comparison. CI, confidence interval.}
\end{table}

\subsection{Exploratory comparisons}\label{sec:3.4}

In 2024--2026, first-round reports were less often positive than later-round reports (31.5\% vs 44.7\%; difference $-$13.2 points, 95\% CI $-$19.7 to $-$6.6) (Table~\ref{tab:3}), and this was also the case among reports from the same year and journal (Supplementary Table~\ref{tab:S1}). The comparison is limited to eligible reports: most later-round reports had fewer than 50 words, so only 282 of 778 (36.2\%) were eligible, compared with 889 of 1,027 first-round reports (86.6\%). In the 145 cases in which the same reviewer had an eligible report on the same article in both the first and a later round, the proportions were similar (46.2\% and 45.5\%; difference 0.7 points, 95\% CI $-$5.4 to 6.9) (Supplementary Tables~\ref{tab:S1} and~\ref{tab:S3}).

The proportion of positive reports was 4.8 points higher in \emph{PLOS ONE} than in \emph{BMC Rheumatology} (38.0\% vs 33.1\%; 95\% CI $-$2.9 to 12.5). Only 5 of the 35 undated \emph{PLOS ONE} reports were positive. Without them, the unadjusted difference was 7.3 points (95\% CI $-$0.8 to 15.1), and among reports from the same year it was 8.6 points (95\% CI 2.0 to 14.9). When the undated reports were assigned to the last year possible, the within-year difference was 6.0 points and its CI included zero ($-$0.4 to 12.4) (Supplementary Table~\ref{tab:S1}).

There was no clear difference between anonymous and identified reviewers (33.9\% vs 36.5\%; difference $-$2.6 points, 95\% CI $-$9.3 to 4.4), including among reports from the same year and journal (Supplementary Table~\ref{tab:S1}). Positive reports were longer than negative ones (median 317 vs 194 words; Supplementary Table~\ref{tab:S1}).

With the article as the unit of analysis, 221 of 438 articles from 2024--2026 (50.5\%; 95\% CI 45.7--55.3) had at least one positive report, compared with none of 433 from before the release of ChatGPT. The yearly increase was also seen in reports from January to June only (Supplementary Table~\ref{tab:S1}).

\subsection{Agreement with GPTZero}\label{sec:3.5}

GPTZero classified as positive none of the 25 reports written before the release of ChatGPT (95\% CI 0--13.3), 4 of the 25 later reports that were negative with Pangram (16.0\%; 6.4--34.7) and 47 of the 50 that were positive (94.0\%; 83.8--97.9). For the period after the release of ChatGPT, the weighted overall agreement was 86.9\% (95\% CI 75.5--96.5) and kappa was 0.71 (0.51--0.91). The estimated proportion of positive reports was 38.5\% (29.4--49.9) with GPTZero and 28.9\% with Pangram (412 of the 1,426 reports from which the subsample was drawn, including the transition period). For 2024--2026 alone and with other definitions of a positive report, kappa ranged from 0.59 to 0.84 (Supplementary Table~\ref{tab:S1}).

\section{Discussion}\label{sec:4}

In this study of 2,470 peer review reports from two journals, about a third of those from 2024--2026 were classified as containing AI-generated text, compared with none of the 1,029 written before the release of ChatGPT. The proportion rose every year from 2023 in both journals and reached 60.5\% in 2026 (to 19 November). In about half of the positive reports from 2024--2026, the whole text was classified as AI-generated.

Previous studies covering several years also found an increase after the release of ChatGPT~\citep{Gartenberg2026,Dong2026,Evanko2025,MadridGarcia2026}. However, most of their figures cannot be compared directly with ours, because they measured different outcomes. Evanko and Di Natale flagged reviewer comments based on an average AI likelihood score~\citep{Evanko2025}, Gartenberg et al. used a continuous score of AI assistance~\citep{Gartenberg2026}, and Dong et al. estimated, from word frequencies, the share of reviewer text generated or substantially modified by AI~\citep{Dong2026}. Only our previous study of titles and abstracts in rheumatology journals used the same definition and the same version of Pangram: 39.5\% of the abstracts from 2026 were positive~\citep{MadridGarcia2026}, compared with 60.5\% of the reports from that year in the present study, although the two types of text differ in length and structure, and the previous study included only abstracts of at least 150 words.

Agreement between Pangram and GPTZero after the release of ChatGPT (kappa 0.71; 95\% CI 0.51--0.91) was similar to that in our previous study of abstracts, which used the same versions of both detectors and the same definitions of a positive text (kappa 0.73; 95\% CI 0.70--0.77 in 3,150 abstracts from 2021--2026)~\citep{MadridGarcia2026}. The CI is wider here mainly because only 75 reports from this period were classified with GPTZero. The two values are not strictly comparable, because the previous one also covered texts written before the release of ChatGPT.

We could study these reports only because they are public. \emph{BMC Rheumatology} has published reviewers' reports with its articles since its launch in 2017. \emph{PLOS ONE} also publishes them, but only when the authors choose to. In most fields, peer review reports are still kept confidential. LLMs can now assist at almost every stage of research, and our results suggest that peer review is no exception. This makes sharing the reports increasingly important. Without them, the peer review process cannot be audited. Publishing reports does not guarantee sound science, but it allows others to see how the work was assessed. Some journals are changing. \emph{Nature} has extended the publication of reviewers' reports to every research article it publishes from manuscripts submitted since 16 June 2025~\citep{TransparentPeer2025}. Rheumatology journals should also consider publishing peer review reports.

However, publishing reports could also have drawbacks. Reviewers may decline invitations if they fear that their reports will be run through a detector and that they will be identified as AI users. Detectors classify some human-written reviews polished with an LLM as AI-generated, which could lead to false accusations~\citep{Saha2026}. This would aggravate an existing problem, because reviewers are already becoming harder to find.

Current rules are also uneven. Rheumatology journals with AI policies generally allow authors to use LLMs, mainly for language editing, but most tell reviewers not to upload manuscripts to AI tools~\citep{Fedorchenko2026}. LLMs also make it easy to raise many concerns, but judging and answering them still takes editors and authors time~\citep{Sun2026}. Publishers should consider agreements with LLM providers that keep manuscripts confidential and prevent their use for model training, and should give reviewers access to these models, with guidance on how to use them well. Reviewers could then use them to improve their reports while complying with journal policies. \emph{NEJM AI} has announced something similar for its editors. From 2027, each original research article sent for review will receive at least one external human review and an AI-assisted review prepared by the handling editor, using licensed tools whose contracts prohibit retaining manuscripts or training on them~\citep{Kohane2026}.

\subsection{Limitations}\label{sec:4.1}

This study has several limitations. First, we did not know how any of the reports had been written, so we could not measure how accurate the detectors were in this sample or establish how common AI use really was. None of the reports written before the release of ChatGPT was positive, which suggests that false positives were rare in these texts. However, the false-positive rate in recent reports remains unknown, and this control does not cover reports written by a reviewer and then edited or translated with an LLM. In a benchmark study, an earlier version of Pangram (3.0) classified 3.1\% of human-written peer reviews polished by an LLM as AI-generated and a further 22.2\% as mixed~\citep{Saha2026}. Reviewers may also have used an LLM to assess the manuscript without copying its text, or may have reworded its output, and the detector could miss these uses.

Second, Pangram Labs does not disclose its training sources in detail, and public reports written before the release of ChatGPT may have been among its human-written examples, which would make our negative control optimistic. However, the company reported in 2024 that it used only human-written datasets from 2021 or earlier~\citep{Emi2024}, and none of the 403 pre-ChatGPT reports on articles published from 2022 onwards, which were not yet public in 2021, was positive. In addition, only one of the 153 reports written in the first seven months after the release was positive.

Third, agreement with GPTZero was assessed in only 100 reports, so the estimates are imprecise. Agreement between two detectors also does not show that either is correct. Detectors need to be updated as new LLMs appear, and our results apply only to the versions used. However, newer LLMs are unlikely to have substantially affected our estimates, because only 37 of the 1,136 dated reports from 2024--2026 were from 29 July 2026, when Pangram 4 was released~\citep{Glickenhaus2026}, or later.

Fourth, the sample does not represent all peer review in rheumatology. We studied two open access journals and only published articles, because reports on rejected manuscripts are not made public. In \emph{PLOS ONE}, reports were available only when the authors had chosen to publish them, and articles were selected by indexing and search terms, without manual screening by topic.

Fifth, the comparisons by journal, reviewer identity and round were exploratory. The higher proportion in later rounds probably reflects, at least in part, which reports were long enough to be included, because we found no clear difference between rounds in reports by the same reviewer. The association between length and positive reports has no causal interpretation. A longer report has more segments that can be flagged, and the use of an LLM may itself lengthen a report. We did not collect information on the reviewers' country, first language or experience, and the CIs do not account for reviewers who wrote reports on more than one article.

Finally, we did not assess whether reviewers had disclosed their use of AI.

\section{Conclusions}\label{sec:5}

In \emph{BMC Rheumatology} and \emph{PLOS ONE}, none of the 1,029 rheumatology peer review reports written before the release of ChatGPT was classified as containing AI-generated text, compared with 34.7\% of those from 2024--2026 and 60.5\% of those from 2026 (to 19 November). The proportion rose in both journals, and in about half of the positive reports from 2024--2026 the whole text was classified as AI-generated. These results do not show how often reviewers actually used LLMs, for what purpose, or whether the quality of their reports changed. As LLMs become more common in research, rheumatology journals should ask reviewers to disclose any use of AI and consider publishing peer review reports, so that the peer review process can be audited from outside the journal.

\section*{Declarations}

\subsection*{Data and code availability}

All the code used in this study, to retrieve the reports, prepare the texts, submit them to Pangram and GPTZero and analyse the results, is available at Zenodo (\url{https://doi.org/10.5281/zenodo.25521770}), together with the aggregated data needed to reproduce the tables and the figure. No peer review report is shared, nor are the cleaned texts or the results returned by Pangram and GPTZero for each report, because they would allow the classification of each report to be linked to a specific article and, in signed reports, to a named reviewer. The original reports remain publicly available on the \emph{BMC Rheumatology} website and, for \emph{PLOS ONE}, in PubMed Central.

\subsection*{Ethics approval}

This study analysed peer review reports that the journals had published openly with the articles, and did not involve human participants; ethics approval was therefore not sought. Results are reported in aggregate by journal and period, and no individual report or reviewer is identified.

\subsection*{Funding}

Pangram Labs provided complimentary API credits for research use, which covered the cost of the Pangram analyses in this study. Pangram Labs had no role in the study design, data collection, analysis, interpretation of the results, writing of the manuscript or the decision to submit it for publication. This research received no other specific grant from funding agencies in the public, commercial or not-for-profit sectors. GPTZero expenses were covered by Alfredo Madrid-García.

\subsection*{Declaration of competing interest}

Alfredo Madrid-García is employed by Roche as a data scientist. This work was carried out independently of that employment, without the use of company facilities, tools, data or confidential information. Alfredo Madrid-García and Beatriz Merino-Barbancho are members of the editorial board of \emph{PLOS Digital Health}, published by PLOS, the publisher of \emph{PLOS ONE}. \emph{PLOS Digital Health} was not included in this study.

Pangram Labs, the developer of one of the AI-text detectors used in this study, provided complimentary API credits for this research (see Funding); Alfredo Madrid-García has received no other payment or compensation from Pangram Labs.

\subsection*{Declaration of generative AI and AI-assisted technologies in the manuscript preparation process}

During the preparation of this work the authors used Claude Opus 5.5 (Anthropic), reasoning Extra, to assist with the code for data collection and analysis, the figures, language editing, and manuscript formatting. After using these tools, the authors reviewed and edited the content as needed and take full responsibility for the content of the published article.

\subsection*{CRediT authorship contribution statement}

\begin{itemize}
\item \textbf{Alfredo Madrid-García}: Conceptualization; Methodology; Software; Formal analysis; Investigation; Data curation; Visualization; Writing -- original draft; Writing -- review \& editing; Resources; Project administration.
\item \textbf{Dalifer Freites-Núñez}: Conceptualization; Writing -- review \& editing.
\item \textbf{Beatriz Merino-Barbancho}: Conceptualization; Software; Visualization; Writing -- review \& editing.
\end{itemize}

\section*{Supplementary material}

\textbf{Supplementary Material}. Supplementary Methods~\ref{sec:S1} (search for \emph{PLOS ONE} articles), Supplementary Methods~\ref{sec:S2} (undated \emph{PLOS ONE} reports), Supplementary Methods~\ref{sec:S3} (statistical analysis), Supplementary Table~\ref{tab:S1} (additional analyses), Supplementary Table~\ref{tab:S2} (amount of text classified as AI-generated) and Supplementary Table~\ref{tab:S3} (first and later reports by the same reviewer).

\bibliographystyle{unsrtnat}
\bibliography{references}

\clearpage
\setcounter{section}{0}
\setcounter{table}{0}
\setcounter{figure}{0}
\renewcommand{\thesection}{S\arabic{section}}
\renewcommand{\thetable}{S\arabic{table}}
\renewcommand{\thefigure}{S\arabic{figure}}
\renewcommand{\theHsection}{S\arabic{section}}
\renewcommand{\theHtable}{S\arabic{table}}
\renewcommand{\theHfigure}{S\arabic{figure}}

\begin{center}
  {\Large\bfseries Supplementary Material}\\[6pt]
  {\large AI-generated text in published peer review reports in rheumatology}\\[4pt]
  \emph{Alfredo Madrid-García, Dalifer Freites-Núñez, Beatriz Merino-Barbancho}
\end{center}

\section*{Supplementary Methods}

\section{Search for PLOS ONE articles}\label{sec:S1}

\emph{PLOS ONE} articles published from 2021 to 2026 were identified from three sources. The counts correspond to the search of 21 December 2026.

\textbf{(A) PLOS taxonomy, PLOS Search API.} subject:"Rheumatology", restricted to full articles in \emph{PLOS ONE} (journal\_key:PLoSONE AND doc\_type:full) published between 1 January 2021 and 31 December 2026.

\textbf{(B) MeSH major topics, PubMed.} "PLoS One"[ta] AND 2021:2026[dp] AND (headings joined with OR), with each of these 17 headings tagged [majr], which also retrieves narrower headings: Rheumatic Diseases; Arthritis; Lupus Erythematosus, Systemic; Scleroderma, Systemic; Spondylarthritis; Vasculitis; Myositis; Sjogren's Syndrome; Antiphospholipid Syndrome; Behcet Syndrome; Fibromyalgia; Gout; Polymyalgia Rheumatica; Osteoarthritis; Mixed Connective Tissue Disease; Still's Disease, Adult-Onset; Hyperostosis, Diffuse Idiopathic Skeletal.

\textbf{(C) Title or abstract, Europe PMC.} ISSN:"1932-6203" AND PUB\_YEAR:[2021 TO 2026] AND (terms joined with OR), with each of these 23 terms searched as TITLE\_ABS:"term": rheumatoid arthritis; lupus; spondyloarthritis; ankylosing spondylitis; psoriatic arthritis; gout; systemic sclerosis; scleroderma; Sjogren; Sjögren; vasculitis; giant cell arteritis; polymyalgia rheumatica; myositis; dermatomyositis; osteoarthritis; fibromyalgia; juvenile idiopathic arthritis; antiphospholipid; Behcet; Behçet; rheumatology; rheumatic.

\textbf{Results.} The sources returned 1,135 (A), 833 (B) and 1,045 (C) articles, 1,515 without duplicates. Of these, 628 were identified by all three sources and 242 by two (A and B, 46; A and C, 88; B and C, 108); these 870 articles were included. The remaining 645 were identified by a single source (A, 373; B, 51; C, 221) and were not included.

\section{Undated PLOS ONE reports}\label{sec:S2}

No date was available for 50 reports, in 23 decision letters from 13 articles; 35 of them were eligible. The manuscripts were received between April 2024 and February 2025 and published by August 2025, so all these reports were written within the 2024--2026 period.

\section{Statistical analysis}\label{sec:S3}

\textbf{Additional thresholds.} Besides the definitions in section~\ref{sec:2.6} of the article, two thresholds were examined (Supplementary Table~\ref{tab:S1}). With the first, a report was positive if at least 30\% of its words were in segments classified as AI-generated or AI-assisted. With the second, it was positive if at least 50 of its words were in segments classified as AI-generated, because a single short segment is enough to meet the primary definition. We also examined, among reports from before the release of ChatGPT, those divided into 10 or more segments, because each additional segment gives the detector another chance to flag the report.

\textbf{Confidence intervals.} In each of the 10,000 bootstrap replicates (seed 20261220), articles were drawn with replacement within each journal, and each article contributed all its reports from the period or year analysed. The limits of the 95\% CI are the 2.5th and 97.5th percentiles. When no report was positive, every replicate would also give zero, so we give the upper limit of the Wilson 95\% CI, which assumes that reports are independent.

\textbf{Differences between periods.} No report from before the release of ChatGPT was positive in either journal or in any sensitivity analysis. The difference in percentage points is therefore always equal to the percentage of positive reports in 2024--2026. The earlier proportion is zero in every bootstrap replicate, so a bootstrap CI for the difference would repeat that of the 2024--2026 percentage and ignore the uncertainty in the earlier one. For this reason, differences between periods are given without a CI.

\textbf{Comparisons within the same year.} The difference between the two groups compared, A and B, was calculated within each stratum: the year in the comparison between journals, and the year and journal in the comparisons by reviewer identity and by round. The differences were combined with Mantel--Haenszel weights, $n_A \times n_B/(n_A + n_B)$, where $n_A$ and $n_B$ are the numbers of reports from each group in the stratum. In the bootstrap, articles were resampled within each journal with all their reports included in the comparison, and the weights were recalculated in each replicate.

\textbf{Undated reports.} The comparisons within the same year exclude the 35 eligible \emph{PLOS ONE} reports without a date. To examine their effect on the comparison between journals, we first repeated the unadjusted comparison without them. We then repeated the comparison within the same year with these reports included, assigning each one to the first year possible and, in a separate analysis, to the last. These years were taken from the dates before and after the decision letter in the editorial history of the article.

\textbf{Reports by the same reviewer.} For each article and reviewer number, the first-round report was paired with the first later eligible report. In signed reports, this number matched the same name in 438 of 439 comparisons between rounds. The bootstrap resampled articles within each journal with all their pairs.

\textbf{Months and articles.} Because the data for 2026 were incomplete, we also analysed only the reports from January to June of 2024, 2025 and 2026. In the analysis by article, an article was positive if at least one of its reports was, and the bootstrap resampled articles within each journal.

\textbf{Agreement with GPTZero.} The 2,435 reports from which the subsample was drawn comprised 1,009 from before the release of ChatGPT and, from after it, 1,014 negative and 412 positive with Pangram. Each later report in the subsample was weighted by the number of reports that it represented: 1,014/25 for those negative with Pangram and 412/50 for those positive. Agreement, kappa and the proportion of positive reports were calculated from the weighted counts. The bootstrap resampled reports within each of these two strata. For 2024--2026 alone, the weights were recalculated with the reports from that period (754/19 and 404/48).

\begin{table}[tbp]
\caption{Additional exploratory analyses.}\label{tab:S1}
\centering\small
\setlength{\tabcolsep}{4pt}
\begin{tabular}{@{}>{\raggedright\hangindent=1em\arraybackslash}p{\dimexpr(\linewidth-4\tabcolsep)*4300/9072\relax}>{\raggedleft\arraybackslash}p{\dimexpr(\linewidth-4\tabcolsep)*1150/9072\relax}>{\raggedleft\arraybackslash}p{\dimexpr(\linewidth-4\tabcolsep)*3622/9072\relax}@{}}
\toprule
\textbf{Analysis} & \textbf{Reports} & \textbf{Estimate (95\% CI)} \\
\midrule
\multicolumn{3}{@{}l}{\textbf{Positive if at least 30\% of the words were in AI-generated or AI-assisted segments}}\\
Before the release of ChatGPT & 0/1,029 & 0\% (0--0.4) \\
2024--2026 & 385/1,171 & 32.9\% (29.3--36.5) \\
\addlinespace[3pt]
\multicolumn{3}{@{}l}{\textbf{Positive if at least 50 words were in AI-generated segments}}\\
Before the release of ChatGPT & 0/1,029 & 0\% (0--0.4) \\
2024--2026 & 373/1,171 & 31.9\% (28.3--35.5) \\
\addlinespace[3pt]
\multicolumn{3}{@{}l}{\textbf{Reports divided into 10 or more segments}}\\
Before the release of ChatGPT & 0/109 & 0\% (0--3.4) \\
\addlinespace[3pt]
\multicolumn{3}{@{}l}{\textbf{Difference between} \textbf{\emph{PLOS ONE}} \textbf{and} \textbf{\emph{BMC Rheumatology}}\textbf{, 2024--2026}}\\
Dated reports only, not adjusted for year & 1,136 & 7.3 points ($-$0.8 to 15.1) \\
Same year, dated reports only (section~\ref{sec:3.4}) & 1,136 & 8.6 points (2.0 to 14.9) \\
Same year, undated reports assigned to the first year possible & 1,171 & 7.3 points (1.0 to 13.6) \\
Same year, undated reports assigned to the last year possible & 1,171 & 6.0 points ($-$0.4 to 12.4) \\
\addlinespace[3pt]
\multicolumn{3}{@{}l}{\textbf{Difference between the first and a later round, 2024--2026}}\\
Same year and journal, dated reports only & 1,136 & $-$9.9 points ($-$16.2 to $-$3.6) \\
Same reviewer and article & 145 pairs & 0.7 points ($-$5.4 to 6.9) \\
\addlinespace[3pt]
\multicolumn{3}{@{}l}{\textbf{Difference between anonymous and identified reviewers, 2024--2026}}\\
Same year and journal, dated reports only & 1,133 & $-$4.1 points ($-$10.6 to 2.3) \\
\addlinespace[3pt]
\multicolumn{3}{@{}l}{\textbf{Positive reports by length, 2024--2026}}\\
50--149 words & 79/360 & 21.9\% (17.3--26.7) \\
150--299 words & 107/386 & 27.7\% (22.9--32.6) \\
300--499 words & 125/244 & 51.2\% (44.7--57.8) \\
500 or more words & 95/181 & 52.5\% (44.4--60.4) \\
\addlinespace[3pt]
\multicolumn{3}{@{}l}{\textbf{Length of the reports, 2024--2026}}\\
Positive reports & 406 & median 317 words (IQR 182--488) \\
Negative reports & 765 & median 194 words (IQR 115--329) \\
\addlinespace[3pt]
\multicolumn{3}{@{}l}{\textbf{Positive reports, January to June only}}\\
2024 & 7/128 & 5.5\% (2.3--9.2) \\
2025 & 94/291 & 32.3\% (26.5--38.3) \\
2026 & 112/201 & 55.7\% (47.8--63.4) \\
\addlinespace[3pt]
\multicolumn{3}{@{}l}{\textbf{Articles with at least one positive report (number of articles)}}\\
Before the release of ChatGPT & 0/433 & 0\% (0--0.9) \\
2024--2026 & 221/438 & 50.5\% (45.7--55.3) \\
\addlinespace[3pt]
\multicolumn{3}{@{}l}{\textbf{Agreement between Pangram and GPTZero after the release of ChatGPT}}\\
As in section~\ref{sec:3.5} & 75 & 86.9\% (75.5--96.5); kappa 0.71 (0.51--0.91) \\
Reports from 2024--2026 only & 67 & 91.7\% (81.4--99.3); kappa 0.82 (0.63--0.98) \\
Pangram also positive if a segment was AI-assisted & 75 & 92.6\% (84.0--98.8); kappa 0.84 (0.67--0.98) \\
GPTZero positive only if labelled as AI-generated, not mixed & 75 & 85.6\%; kappa 0.59 \\
\bottomrule
\end{tabular}
\tabnote{95\% CIs were obtained as described in section~\ref{sec:2.8} and, for agreement, section~\ref{sec:2.7} of the article, with further details in Supplementary Methods~\ref{sec:S3}. Differences are \emph{PLOS ONE} minus \emph{BMC Rheumatology}, first round minus later, and anonymous minus identified. With GPTZero positive only if labelled as AI-generated, 0 of 25 Pangram-negative reports and 25 of 50 Pangram-positive reports were positive; no CI is given because the bootstrap keeps the first proportion at zero in every replicate. The criterion of at least 50 words in AI-generated segments is separate from the minimum length of 50 words for eligibility and from the threshold of 50\% of the words in Table~\ref{tab:3}: 33 of the 406 positive reports from 2024--2026 had fewer than 50 words in these segments. Reports with many segments give the detector more chances to flag one; before the release of ChatGPT, no report was positive, however many segments it had. Length: the number of words of the report; longer reports have more segments that can be flagged, and the use of an LLM may itself lengthen a report. January to June: restricting the months does not correct for the time from review to publication, which leaves out recent reviews of articles not yet published. Articles: the 95\% CI was obtained by resampling articles, or with the Wilson method when none was positive; articles had a mean of 2.4 eligible reports before the release of ChatGPT and 2.7 in 2024--2026, and none had reports in both periods. IQR, interquartile range; LLM, large language model.}
\end{table}

\begin{table}[tbp]
\caption{Amount of text classified as AI-generated.}\label{tab:S2}
\centering\small
\setlength{\tabcolsep}{4pt}
\begin{tabular}{@{}>{\raggedright\hangindent=1em\arraybackslash}p{\dimexpr(\linewidth-8\tabcolsep)*2700/9072\relax}>{\raggedleft\arraybackslash}p{\dimexpr(\linewidth-8\tabcolsep)*900/9072\relax}>{\raggedleft\arraybackslash}p{\dimexpr(\linewidth-8\tabcolsep)*1900/9072\relax}>{\raggedleft\arraybackslash}p{\dimexpr(\linewidth-8\tabcolsep)*1786/9072\relax}>{\raggedleft\arraybackslash}p{\dimexpr(\linewidth-8\tabcolsep)*1786/9072\relax}@{}}
\toprule
\textbf{Reports} & \textbf{Number} & \textbf{Fully AI-generated: number; \% (95\% CI)} & \textbf{Mean \% of AI-generated words per report (95\% CI)} & \textbf{AI-generated words as \% of all words (95\% CI)} \\
\midrule
Before the release of ChatGPT & 1,029 & 0; 0\% (0--0.4) & 0\% & 0\% \\
2024--2026 & 1,171 & 202; 17.3\% (14.3--20.3) & 27.0\% (23.8--30.4) & 32.7\% (28.5--36.9) \\
2024--2026, \emph{BMC Rheumatology} & 797 & 129; 16.2\% (12.5--19.9) & 26.1\% (22.1--30.2) & 33.0\% (28.0--38.0) \\
2024--2026, \emph{PLOS ONE} & 374 & 73; 19.5\% (14.4--24.6) & 29.0\% (23.1--34.9) & 32.0\% (24.4--39.7) \\
2023 & 255 & 2; 0.8\% (0--2.0) & 1.5\% (0.2--3.4) & 1.4\% (0.2--2.9) \\
2024 & 367 & 11; 3.0\% (1.1--5.1) & 6.9\% (4.1--10.0) & 7.2\% (4.2--10.5) \\
2025 & 506 & 97; 19.2\% (15.3--23.2) & 30.7\% (26.2--35.2) & 36.4\% (30.8--42.3) \\
2026 (to 19 November) & 263 & 91; 34.6\% (26.5--42.5) & 50.5\% (42.9--57.7) & 59.7\% (52.0--66.7) \\
\bottomrule
\end{tabular}
\tabnote{Fully AI-generated: all the words of the report in segments classified as AI-generated. Mean per report: every report counts the same, whatever its length, and reports with no AI-generated segment count as 0\%. Percentage of all words: longer reports count more. Word counts are those returned by Pangram; AI-assisted segments are not counted as AI-generated. 95\% CIs were obtained as described in section~\ref{sec:2.8} of the article; none is given for means and word percentages before the release of ChatGPT, because all their values were zero. The 35 undated \emph{PLOS ONE} reports are included in 2024--2026 but not in the yearly figures; 2023 includes the reports from January to December.}
\end{table}

\begin{table}[tbp]
\caption{First and later reports by the same reviewer, 2024--2026.}\label{tab:S3}
\centering\small
\setlength{\tabcolsep}{4pt}
\begin{tabular}{@{}>{\raggedright\hangindent=1em\arraybackslash}p{\dimexpr(\linewidth-6\tabcolsep)*3672/9072\relax}>{\raggedleft\arraybackslash}p{\dimexpr(\linewidth-6\tabcolsep)*1800/9072\relax}>{\raggedleft\arraybackslash}p{\dimexpr(\linewidth-6\tabcolsep)*1800/9072\relax}>{\raggedleft\arraybackslash}p{\dimexpr(\linewidth-6\tabcolsep)*1800/9072\relax}@{}}
\toprule
\textbf{First-round report} & \textbf{Later report negative} & \textbf{Later report positive} & \textbf{Total} \\
\midrule
Negative & 68 & 10 & 78 \\
Positive & 11 & 56 & 67 \\
Total & 79 & 66 & 145 \\
\bottomrule
\end{tabular}
\tabnote{Pairs of eligible reports by the same reviewer on the same article: the first-round report and the first later eligible report. Positive: at least one segment classified as AI-generated. The similar proportions in the first round and in later rounds (Supplementary Table~\ref{tab:S1}) do not show that they are equivalent: the 95\% CI of the difference is wide, and the pairs include only reviewers whose later report had at least 50 words.}
\end{table}

\end{document}